\documentclass{IEEEtran}
\IEEEoverridecommandlockouts
\usepackage{graphicx}
\usepackage{booktabs}
\usepackage{cite}
\usepackage{url}
\usepackage{xcolor}
\usepackage{tikz}
\usepackage{lmodern}
\usepackage[T1]{fontenc}
\usepackage{hyperref}
\usepackage{orcidlink}
\usepackage{amsmath,amssymb,amsfonts}
\usepackage{graphicx}
\usepackage{textcomp}
\usepackage{booktabs}
\usepackage{array}
\usepackage{url}

\usepackage[utf8]{inputenc}
\usepackage[blocks]{authblk}

\usetikzlibrary{arrows.meta,positioning}
\definecolor{cblue}{HTML}{2E6FA7}
\definecolor{cverm}{HTML}{D55E00}
\definecolor{cpurp}{HTML}{8E63A6}
\definecolor{cgrey}{HTML}{8A8A8A}

\newcommand{\eps}{\varepsilon}
\newcommand{\cosB}{\mathrm{cos}_{B}}
\newcommand{\cosA}{\mathrm{cos}_{A}}

\begin{document}

\title{Hiding a Voice From Speaker Encoders:\\
Adversarial Protection Trained Over Measured Room Channels\\
{\large Evaluated Through Channel Models, Human Listeners and a Real Air Gap}}

\author[1]{Bhavishay Sheoran\,\orcidlink{0009-0000-5298-5217}}
\author[1,2]{Mayank Goswami,\orcidlink{0000-0001-8829-9980}\thanks{Corresponding author: mayank.goswami@ph.iitr.ac.in}}
\affil[1]{Department of Physics, IIT Roorkee}
\affil[2]{MF School of AI and DS, IIT Roorkee \authorcr \small \texttt{mayank.goswami@ph.iitr.ac.in}}

\maketitle

\providecommand{\pending}[1]{\textcolor{red}{\textbf{[#1]}}}

\begin{abstract}
Adversarial perturbations can stop a speaker encoder from extracting a
talker's identity. The tools are standard---projected gradient descent,
Expectation over Transformation (EOT) and room impulse responses---but the
closest protection methods optimise without any room response, so it is open
whether the channel model used in optimisation matters. We contribute an
experimental protocol and its findings. We measured four acoustic channels by
exponential sine sweep with consumer devices, trained the protection over
three and tested it on the fourth, and judged it with an independently trained
encoder and a threshold set under the evaluation conditions. At $\eps=0.004$ (SNR
$23.9$~dB, PESQ $2.07$, ESTOI $0.86$) the independent encoder's identification
rate falls from $98\%$ to $28\%$ (20 speakers $\times$ 4 held-out channels,
5 runs). Against simulated channels matched in number, reverberation time and
post-processing, training on measured channels lowers the judge's similarity
by a further $0.045$ ($95\%$ CI $0.036$--$0.054$) at equal budget and $0.039$
at equal SNR. A control shows that about $80\%$ of this advantage comes from a
spectral colouring shared by all measured responses, including the held-out
test channel, much of it made by our deconvolution: with it added, simulated
responses come within $0.007$, and a larger simulated set lowers the
similarity further than the measured ones. In a feasibility test with one
clip re-recorded in four rooms, free of this processing, the protection
lowered the judge's similarity in every room, but less than through the
channel models, and the adversary still succeeded in three of the four.
In a controlled listening test with $28$ listeners, the protected speech was
rated $1.2$ points lower in quality ($4.15$ to $2.97$ on a five-point scale)
and judged the same talker less often ($76\%$ to $60\%$), with no detectable
change in the share of words understood.
\end{abstract}


\section{Introduction}

A voice-cloning system needs only a few seconds of speech. A speaker encoder
reduces that audio to a fixed-length embedding capturing vocal identity, and a
synthesiser then generates arbitrary new utterances in that voice. The
defensive response studied here is to add a perturbation to speech
\emph{before} it is released, chosen so that a human still hears the original
talker while the encoder's embedding moves away from the true identity.

Most evaluations of this defence are digital: perturbations are computed on a
waveform file, applied to that file, and evaluated on that file. In the
closest protection methods we compare (Table~\ref{tab:related}) the
perturbation is optimised without any room response, and two of them report
physical tests in which the protection is played through a loudspeaker and
recorded.
Robustness to the room has been pursued much further in attacks on speech and
speaker recognition, with simulated~\cite{qin,xie2020} and
measured~\cite{metamorph} impulse responses. But the threat that motivates the
defence is physical---a voice is spoken aloud, crosses a room and is captured
by a microphone---and for protection against speaker encoders a basic design
question has not, in the works we compare, been tested under matched
conditions: \emph{which} channel model should the perturbation be optimised
over?

\textbf{What is and is not new.} Every component here is standard: projected
gradient descent~\cite{madry}, Expectation over
Transformation~\cite{eot}, x-vector-style speaker encoders~\cite{xvector} and
impulse responses measured by exponential sine sweep~\cite{farina}. The
contribution is an experimental protocol and what it found.

\textbf{Contributions.}
\begin{enumerate}\itemsep1pt
\item \emph{A protocol} for evaluating voice protection over real channels:
four channels measured with consumer devices, leave-one-channel-out training
and testing, an independently trained judge never used in optimisation, a
decision threshold derived under the evaluation conditions, channel-matched
enrolment, comparisons at equal budget and at equal SNR, and repeated
optimisation runs (Sections~\ref{sec:measure} and~\ref{sec:setup}).
\item \emph{A matched comparison of channel models, and a control.} Against
simulated channels matched in number, reverberation time and post-processing,
training over measured channels lowers the independent judge's similarity by
$0.045$ more, in all four held-out rooms and all five runs
(Section~\ref{sec:simvsmeas}). A control shows that about $80\%$ of this
advantage comes from a spectral colouring shared by the measured training and
test channels, much of it made by our deconvolution, a step the simulated
responses do not go through (Section~\ref{sec:colouring}).
\item \emph{Ablations.} Removing any step of the measurement processing from
the training responses weakens the protection; because the test channel keeps
every step, this is consistent with matching its processing
(Section~\ref{sec:ablation}).
\item \emph{The operating point.} Through held-out measured channels the
protection cuts an independent adversary's identification rate from $98\%$ to
$28\%$, with identity, quality (PESQ) and intelligibility (STOI, ESTOI)
reported separately (Section~\ref{sec:main}).
\item \emph{A physical feasibility test.} One protected clip, played and
re-recorded in four rooms, lowers the independent judge's similarity in every
room but by less than through the channel models; we measure a gap between
modelled and real recordings that may explain this, and show that extending
EOT to the non-linear stages of the chain helps only slightly
(Sections~\ref{sec:airgap} and~\ref{sec:fullchain}).
\item \emph{Listening tests.} An uncontrolled test with $22$ listeners and a
controlled test, with its analysis fixed before data collection, with
$28$ listeners, which shows that the protection is clearly audible
(Section~\ref{sec:listening}).
\item \emph{Negative results and corrections.} Four attempts to improve
transfer that did not help (Section~\ref{sec:negative}), and ten
methodological errors made during the project, with how each was corrected
or accounted for (Section~\ref{sec:corrections}).
\end{enumerate}

\textbf{Constraints.} A course requirement forbade pretrained models. Every
network here was trained from scratch and all code was written for this
project. The constraint shapes the results and we return to it in
Section~\ref{sec:limits}.

\section{Related Work}

\begin{table*}[t]
\centering
\caption{Closest published protection methods, as described in their papers.
Room model: whether any room or channel response is used while the
perturbation is optimised. Re-recorded: whether the protection was played
through a loudspeaker and recorded again. Unseen model: whether the protection
was evaluated on a model not used in optimisation. Listeners: whether people
judged the protected audio.}
\label{tab:related}
\footnotesize
\setlength{\tabcolsep}{3.2pt}
\renewcommand{\arraystretch}{1.12}
\begin{tabular}{@{}>{\raggedright\arraybackslash}p{2.45cm}
                >{\raggedright\arraybackslash}p{3.05cm}
                >{\raggedright\arraybackslash}p{2.75cm}
                >{\raggedright\arraybackslash}p{3.05cm}
                >{\raggedright\arraybackslash}p{2.85cm}
                >{\raggedright\arraybackslash}p{2.6cm}@{}}
\toprule
Work & Protects against & Room model & Re-recorded & Unseen model & Listeners\\
\midrule
AttackVC~\cite{attackvc}, SLT'21 & voice conversion (two zero-shot models)
 & none & no & proxy-trained models (black-box) & yes (same-speaker judgements)\\
VoiceBlock~\cite{voiceblock}, NeurIPS'22 & speaker recognition, real time
 & none (clean speech, no augmentation) & no (``over-the-line'') & one unseen
 model & yes (crowdsourced, MUSHRA-style)\\
AntiFake~\cite{antifake}, CCS'23 & speech synthesis (encoder ensemble)
 & none & no & yes, incl.\ a commercial synthesiser & yes ($24$; usability
 and quality)\\
Voice Guard~\cite{voiceguard}, IJCAI'23 & voice conversion & none & no
 & across two VC models & no (predicted MOS)\\
V-Cloak~\cite{vcloak}, USENIX Sec.'23 & speaker recognition (anonymisation),
 real time & none (RIRs named as future work) & no & yes, four further
 verifiers incl.\ a commercial one & yes ($102$)\\
SafeSpeech~\cite{safespeech}, USENIX Sec.'25 & TTS fine-tuning and zero-shot
 cloning & none & yes: protective noise played live, recorded at $50$\,cm
 & yes, unseen zero-shot models & yes ($80$)\\
SpeechShield~\cite{speechshield}, DSN'26 & TTS training & none & yes: laptop
 and external loudspeakers and microphones, $30$--$45$\,cm & across TTS
 architectures & no (objective metrics)\\
\midrule
\textbf{This work} & speaker encoders (identity extraction) &
 \textbf{measured} responses of 3 rooms, the 4th held out; matched simulated
 controls & yes: one clip in four rooms (feasibility) & yes, an independent
 encoder never used in optimisation & yes ($22$, uncontrolled); controlled
 test ($28$)\\
\bottomrule
\end{tabular}
\end{table*}

\textbf{Protection against cloning and recognition.}
Table~\ref{tab:related} summarises the closest protection methods as their
papers describe them. AttackVC~\cite{attackvc} and Voice
Guard~\cite{voiceguard} perturb speech so that voice-conversion models fail to
reproduce the speaker; Voice Guard keeps its perturbation below a
psychoacoustic masking threshold. AntiFake~\cite{antifake} optimises against
an ensemble of speaker encoders and steers the embedding toward a dissimilar
target. SafeSpeech~\cite{safespeech} and SpeechShield~\cite{speechshield}
target the training or fine-tuning of synthesisers; SpeechShield couples the
perturbation to timbre through harmonic-energy and spectral-flatness losses.
VoiceBlock~\cite{voiceblock} and V-Cloak~\cite{vcloak} act on speaker
recognition directly and in real time. None of these optimises over a room
response. SafeSpeech and SpeechShield report physical tests---protective noise
played live and recorded at $50$~cm, and protected audio played and recorded
with laptop and external devices at $30$--$45$~cm---without modelling the
room. From the attacker's side, De-AntiFake~\cite{deantifake} shows that
purification can remove much of a protective perturbation; we do not test
purification (Section~\ref{sec:limits}).

\textbf{Robustness to the acoustic channel.} Expectation over
Transformation~\cite{eot} is the standard device for making adversarial
examples survive a physical channel: the gradient is averaged over a
distribution of transformations, so the perturbation is optimised for a family
of channels rather than one realisation. For speech recognition, Qin et
al.~\cite{qin} optimised over simulated environmental distortions, and
Metamorph~\cite{metamorph} used $370$ \emph{measured} channel impulse
responses from four public datasets and demonstrated attacks over the air in
an office building, noting that such datasets cannot cover all channel
conditions. For speaker recognition, Xie et al.~\cite{xie2020} trained
universal perturbations over impulse responses simulated for one shoebox room,
without a physical test. These
attacks try to be \emph{recognised} as someone; protection tries \emph{not} to
be recognised, but the channel problem is the same.

\textbf{Where this paper sits.} Measured impulse responses and over-the-air
tests are therefore not new in themselves. What we did not find among the
protection methods above is a controlled test of whether the channel model
used in optimisation matters: measured against simulated responses with the
number of channels, the post-processing, the reverberation time, the budget
and the SNR matched, evaluated through a held-out measured channel by a judge
never used in optimisation. That comparison, a control for the colouring that
the measured channels share, its ablations, and a physical feasibility check
are the content of this paper.

\section{Threat Model and Problem Statement}

\begin{figure}[t]
\centering
\scriptsize
\begin{tikzpicture}[
  node distance=3.2mm,
  box/.style={draw=cgrey,line width=0.5pt,rounded corners=1.2pt,
              inner sep=2.6pt,align=center,font=\scriptsize,minimum height=5.2mm},
  phys/.style={box,draw=cverm,fill=cverm!8},
  dig/.style={box,draw=cblue,fill=cblue!8},
  adv/.style={box,draw=cpurp,fill=cpurp!8},
  ar/.style={-{Latex[length=1.5mm,width=1.1mm]},line width=0.5pt,draw=cgrey}]
\node[box,draw=cverm,densely dashed,fill=cverm!5] (meas)
      {transformation distribution $\mathcal{H}$ \ (measured by\\
       exponential sine sweep in 4 real rooms)};
\node[dig,below=6mm of meas] (pgd) {PGD\,+\,EOT\\$\|\delta\|_\infty\!\le\!\eps$};
\node[dig,left=of pgd] (x)   {speech\\$x$};
\node[dig,right=of pgd] (xp) {protected\\$x+\delta$};
\node[phys,below=6mm of xp] (spk) {loudspeaker};
\node[phys,left=of spk]  (room) {room $h^{\star}$};
\node[phys,left=of room] (mic)  {microphone};
\node[adv,below=6mm of mic] (enc) {encoder $f_B$\\(never seen)};
\node[adv,right=of enc] (cmp) {compare with\\enrolment};
\node[adv,right=of cmp] (dec) {identity?};
\draw[ar] (x) -- (pgd);   \draw[ar] (pgd) -- (xp);
\draw[ar] (xp) -- (spk);  \draw[ar] (spk) -- (room);
\draw[ar] (room) -- (mic);\draw[ar] (mic) -- (enc);
\draw[ar] (enc) -- (cmp); \draw[ar] (cmp) -- (dec);
\draw[ar,draw=cverm,densely dashed]
      (meas) -- node[right,font=\tiny,inner sep=1.5pt,text=cverm]
      {$h\!\sim\!\mathcal{H}$} (pgd);
\node[font=\tiny,text=cverm,right=1mm of room,yshift=-3.8mm,inner sep=0pt]
      {$h^{\star}\notin\mathcal{H}$};
\end{tikzpicture}
\caption{Threat model. Blue: digital, under the talker's control. Orange: the
physical path. Purple: the adversary, whose encoder is never used during
optimisation. The dashed box is the transformation distribution; its contents
are the subject of this paper. The orange path also contains stages that no
impulse response describes---loudspeaker saturation, microphone gain control,
clock drift and lossy coding. Section~\ref{sec:airgap} suggests that these
stages and the colouring added by our measurement processing (C10), rather
than reverberation, separate the modelled channel from the physical one.}
\label{fig:pipeline}
\end{figure}
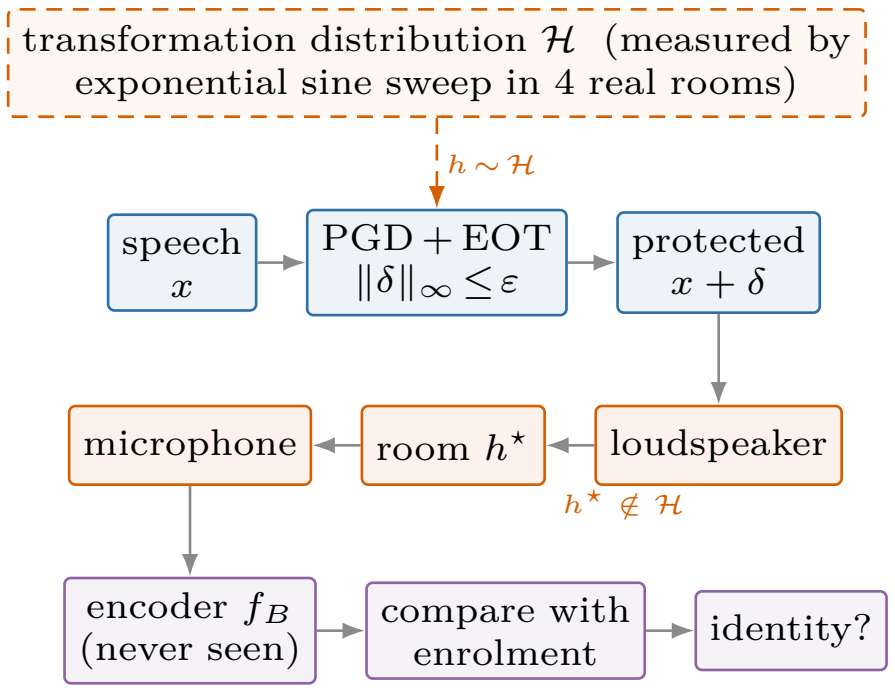

\textbf{Actors.} A \emph{talker} releases speech. An \emph{adversary} obtains a
recording and wishes to decide whether it belongs to a particular enrolled
identity---the step on which any downstream cloning depends.

\textbf{Adversary knowledge.} The adversary is \emph{black-box} with respect to
the protection: the encoder used to construct the perturbation (model~A) is
not the encoder used to evaluate it (model~B), which is independently trained
with a different architecture, parameter count and seed. White-box numbers
against model~A are reported for completeness only; an attack evaluated on the
network it was optimised against measures nothing about generalisation.

\textbf{Adversary enrolment.} We assume an adversary who knows recordings are
reverberant and enrols accordingly. In the computational experiments the
enrolment embedding is the normalised mean of the victim's enrolment utterance
and that utterance convolved with each \emph{training} channel. In the
physical experiment (Section~\ref{sec:airgap}) it is the mean over actual
re-recordings of the victim made in the other rooms. Both are strictly more
generous to the adversary than enrolling on pristine digital audio;
Section~\ref{sec:corrections} explains why that generosity is necessary.

\textbf{Objective.} Given speech $x$, find $\delta$ with
$\|\delta\|_\infty \le \eps$ such that for an unseen channel and an unseen
encoder $f_B$, the cosine similarity to the victim's enrolment falls below the
encoder's decision threshold, while $x+\delta$ remains acceptable to a human.

\section{Speaker Encoders Trained From Scratch}

\textbf{Corpus and split.} LibriSpeech \texttt{train-clean-100}
\cite{librispeech}: $28{,}539$ utterances, $251$ speakers, $16$~kHz. The split
is \emph{speaker-disjoint}---speakers shuffled with a fixed seed and divided
$200$/$51$. A clip-level split would let the same voice appear on both sides
and would inflate every verification number here.

\textbf{Front end.} A $400$-sample ($25$~ms) Hann window at $160$-sample
($10$~ms) hop, $512$-point FFT, $80$-band mel filterbank (HTK), log
compression. The Hann window is used rather than a rectangular one because its
side lobes fall at about $-31$~dB against $-13$~dB; rectangular leakage would
place energy in mel bands where the signal has none.

\textbf{Architectures.} All three encoders share a pattern: a 2-D
convolutional trunk over the log-mel spectrogram, statistics pooling
(concatenated mean and standard deviation over time, after~\cite{xvector}), a
linear projection to an embedding, and a classification head used only in
training. After training the head is discarded and identity is compared by
cosine similarity between $\ell_2$-normalised embeddings. The three differ
deliberately:

\begin{itemize}\itemsep1pt
\item \textbf{A} (attacked): four blocks, $3\times3$ kernels, $192$-dim,
$0.53$M parameters; EER $0.92\%$ on clean held-out speakers.
\item \textbf{B} (independent judge): five blocks beginning with a $5\times5$
kernel, an extra time-strided block, $256$-dim, $1.65$M parameters, different
seed. \emph{Never used in any optimisation.}
\item \textbf{C} (ensemble candidate): five blocks with dilated convolutions,
$320$-dim, different seed; EER $8.50\%$.
\end{itemize}

Training is cross-entropy over the $200$ training speakers with Adam.

\section{Protection Method}

\subsection{Projected gradient descent}

We use projected gradient descent~\cite{madry}. With $e_0 = f(x)/\|f(x)\|$
the embedding of the unprotected signal,
\begin{equation}
\min_{\|\delta\|_\infty\le\eps}\;
\left\langle \frac{f(x+\delta)}{\|f(x+\delta)\|},\, e_0 \right\rangle ,
\end{equation}
updated by the sign of the gradient,
\begin{equation}
\delta \leftarrow \Pi_{\|\cdot\|_\infty\le\eps}
\bigl(\delta - \alpha \,\mathrm{sign}(\nabla_\delta L)\bigr),
\qquad \alpha=\eps/10,
\end{equation}
for $K=300$ iterations. The sign is not a heuristic: under an $\ell_\infty$
constraint it is the exact maximiser of the linearised objective, by H\"older
duality between $\ell_\infty$ and $\ell_1$.

\subsection{Expectation over transformation}
\label{sec:eot}

A perturbation optimised for the clean signal is optimised for one point in
signal space; a channel moves the signal elsewhere. Following~\cite{eot} we
optimise the expected objective over a distribution of channels,
\begin{equation}
\min_{\|\delta\|_\infty\le\eps}\;
\mathbb{E}_{h\sim\mathcal{H}}\left[
\left\langle \frac{f(T_h(x+\delta))}{\|f(T_h(x+\delta))\|},\, e_0 \right\rangle
\right],
\end{equation}
estimated with $B=4$ samples per iteration. The question this paper studies is
what $T_h$ should be. We take it first to be convolution with a
\emph{measured} impulse response (Section~\ref{sec:measure}), compare that
with simulated responses under matched conditions
(Section~\ref{sec:simvsmeas}), and then, in Section~\ref{sec:fullchain},
extend it toward the full physical chain. After convolution the channel output
is rescaled to the peak amplitude of its input, so that channels differ in
colour and decay rather than in gain (\emph{output-level normalisation}).

\subsection{Measuring the channels}
\label{sec:measure}

\textbf{Excitation.} An exponential sine sweep from $20$~Hz to $8$~kHz over
$10$~s, with $1$~s lead-in and $2$~s tail, played from a laptop loudspeaker
and captured by a smartphone held fixed. The exponential sweep is preferred to
noise or an impulse because its harmonic distortion products appear at
negative time in the deconvolved response and can be separated from the linear
part~\cite{farina}.

\textbf{Deconvolution.} With $Y$ the recorded and $X$ the reference spectrum,
\begin{equation}
H(f)=\frac{Y(f)\,X^{*}(f)}{|X(f)|^{2}+\lambda(f)} ,
\end{equation}
with $\lambda$ \emph{frequency dependent}. Some regularisation is essential:
below $20$~Hz the sweep has almost no energy, so the denominator approaches
zero, and below $150$--$250$~Hz a laptop loudspeaker radiates almost nothing,
so the recording there contains only room noise; a naive inverse turns both
into large spurious low-frequency components (Section~\ref{sec:corrections},
C3). We set $\lambda(f)=10^{-2}\max_f|X(f)|^{2}\,[1+10^{4}(1-\beta(f))]$ and
multiply $H$ by $\beta$, the smooth band-pass weight defined below; so
$\lambda$ is $10^{-2}$ of the peak power inside $250$~Hz--$7$~kHz and rises
toward the band edges to four orders of magnitude more. This choice colours
the band (C10). The power of an exponential sweep falls as $1/f$, so at
$5$~kHz $|X|^2$ is about $300$ times below its peak and smaller than
$\lambda$, and the regularisation attenuates high frequencies; the rise of
$\lambda$ toward the band edges reaches well into the band. Every measured
response carries the resulting colouring.

\textbf{Out-of-band handling.} A filter that is zero below $250$~Hz does not
describe a room---it describes a high-pass filter, and convolving speech with
it removes the fundamental and first formant. We therefore blend the measured
response in-band with unit gain out-of-band,
\begin{equation}
H_{\mathrm{final}} = \beta(f)\,H_{\mathrm{meas}}(f)
                   + \bigl(1-\beta(f)\bigr)\,e^{-j2\pi f t_0},
\end{equation}
$\beta$ a smooth band-pass weight and the second term a unit impulse at the
direct-path delay. The measured response is normalised to unit direct-path
amplitude \emph{before} the blend so the two terms are commensurate. The
responses are kept to $1$~s.

\textbf{Reverberation time.} $RT_{60}$ by Schroeder backward
integration~\cite{schroeder}, fitted between $-5$ and $-25$~dB and
extrapolated ($T_{20}\times3$), with the decay curve truncated at the noise
floor.

\section{Experimental Setup}
\label{sec:setup}

\textbf{Rooms.} Four channels: two microphone positions in a large room
(centre and corner), a normal-sized room, and a stairwell. Within a room the
loudspeaker and microphone stay fixed, so one impulse response describes the
geometry for every clip recorded there. The same laptop loudspeaker and
smartphone are used in every room.

\textbf{Protocol.} Leave-one-out throughout: the perturbation is optimised by
EOT over three channels and evaluated on the fourth, measured one. The main
evaluation uses $20$ held-out speakers, one utterance each, so every condition
has $n=80$ speaker$\times$room trials.

\textbf{Decision threshold.}
\label{sec:threshold}
A threshold is meaningful only under the conditions in which it was measured.
We compute the equal-error threshold for each judge under the evaluation
conditions---reverberant test audio, channel-matched enrolment---using $30$
held-out speakers across the $4$ rooms ($n=120$ genuine and $120$ impostor
trials per judge):

\begin{center}\footnotesize
\setlength{\tabcolsep}{3.5pt}
\begin{tabular}{lccc}
\toprule
Judge & EER & $\tau$ & genuine / impostor \\
\midrule
A (white-box) & $18.33\%$ & $0.734$ & $0.797\pm0.089$ / $0.651\pm0.098$\\
B (independent) & $16.25\%$ & $0.793$ & $0.839\pm0.056$ / $0.700\pm0.086$\\
\bottomrule
\end{tabular}
\end{center}

These are far from model~A's clean-speech threshold of $0.463$ at $0.92\%$
EER: reverberation and channel-matched enrolment degrade both verifiers
substantially. Using the clean threshold would be a serious error, and we made
it before correcting it (C2).

\textbf{Equal budget and equal SNR.} Comparisons are made two ways. At
\emph{equal budget} every condition uses the same $\eps$. At \emph{equal SNR},
in each trial, every perturbation is afterwards scaled down to the SNR of the
quietest of the ten protected conditions (median $25.4$~dB at $\eps=0.004$
and $31.0$~dB at $\eps=0.002$); scaling down never violates the $\eps$
constraint, and no condition can then win by being louder.

\textbf{Repeated runs.} The only randomness in the optimisation is which
training channels are drawn at each step (and, for one simulated condition,
which simulated responses are chosen). Every condition of
Sections~\ref{sec:simvsmeas}, \ref{sec:ablation} and~\ref{sec:main} was run five times at
$\eps=0.004$ and three times at $\eps=0.002$, each run with its own fixed
seed.

\textbf{Statistics.} For each condition every speaker$\times$room trial is
averaged over runs, and conditions are compared by paired differences over the
$80$ trials: the mean with a $t$-based $95\%$ confidence interval (for
$\cosB$, bootstrap intervals agree to within $0.001$), paired $t$ and Wilcoxon
tests, and Holm correction within each comparison table. The four trials of
one speaker share a voice and are not independent, so every comparison is
also made at the speaker level: a $t$-test over the $20$ speaker means and a
speaker-cluster bootstrap that resamples speakers with all their trials
($10{,}000$ resamples, percentile interval). We state every case in which the
speaker level disagrees with the trial level. The rule for reading the
comparison was fixed before the run: a statement that one condition protects
better is made only if the $95\%$ interval of the paired difference excludes
zero at both equal budget and equal SNR.

\textbf{Perceptual measures.} SNR of the perturbation, $20\log_{10}$ of the
ratio of the standard deviations of speech and perturbation; wideband
PESQ~\cite{pesq} for quality; STOI~\cite{stoi} and ESTOI~\cite{estoi} for
intelligibility. All three are signal-processing measures, not trained models.
Because $\eps$ bounds the perturbation in absolute amplitude, the resulting
SNR depends on the loudness of the source clip. The 80-trial evaluation uses
each utterance at its recorded level; the clip re-recorded in the rooms and
the listening-test clips were level-normalised before protection (C7).

\section{Results}

\subsection{Channel characterisation}

\begin{table}[t]
\centering
\caption{Measured acoustic channels. Early energy is the fraction of impulse
response energy arriving within $50$~ms.}
\label{tab:rooms}
\footnotesize
\begin{tabular}{lccc}
\toprule
Channel & $RT_{60}$ (s) & Early energy & real--sim\\
\midrule
Normal room        & $0.42$ & $97.6\%$ & $0.364$\\
Large room, centre & $1.05$ & $93.4\%$ & $0.323$\\
Large room, corner & $1.81$ & $95.4\%$ & $0.296$\\
Stairwell          & $1.58$ & $76.5\%$ & $0.389$\\
\bottomrule
\end{tabular}
\end{table}

\begin{figure*}[t]
\centering
\includegraphics[width=0.96\textwidth]{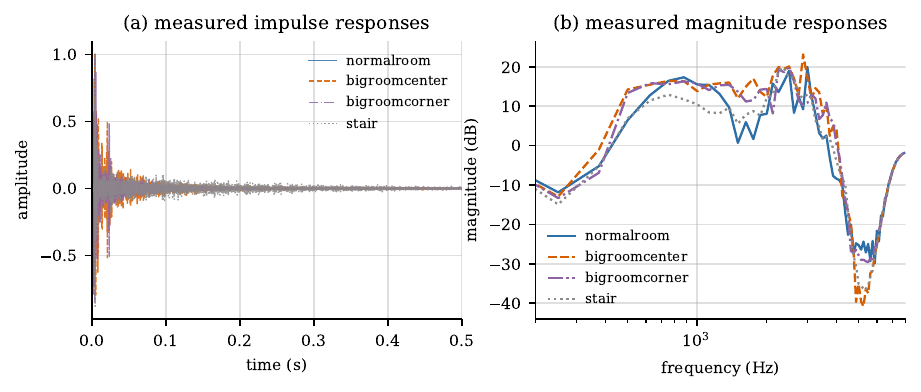}
\caption{The four measured channels. (a) impulse responses; (b) magnitude
responses. The curves share a common gross shape: a fall below about
$500$~Hz and a deep dip between $5$ and $6$~kHz. Our processing produces both
by itself: applied to a perfectly flat channel it returns $-30$~dB at
$350$~Hz and $-37$~dB at $5.5$~kHz relative to $1$~kHz (C10). The
loudspeaker and microphone common to all four measurements may add to the
shape; the rooms differ in the fine structure and in the decay of (a). Every
held-out test channel carries the same shape (Section~\ref{sec:colouring}).}
\label{fig:channels}
\end{figure*}

Table~\ref{tab:rooms} and Fig.~\ref{fig:channels} characterise the channels.
The stairwell is distinguished not by decay time---the large room's corner is
longer---but by its direct-to-reverberant ratio: only $76.5\%$ of its energy
arrives in the first $50$~ms against $93$--$98\%$ for the rooms. That is the
signature of a tall, hard-surfaced space, and it makes the stairwell the most
demanding held-out channel.

The \emph{real--sim} column anticipates the physical result. It compares the
embedding of a clip convolved with the measured response against the embedding
of the same clip physically recorded in that room. Values of $0.30$--$0.39$
say that the measured channel reproduces the direction of the real degradation
but not its character. We return to this in Section~\ref{sec:airgap}.

\subsection{Measured versus simulated channels, matched}
\label{sec:simvsmeas}

\begin{table*}[t]
\centering
\caption{Matched comparison and ablations. Mean $\cosB$ (independent judge,
lower is better) and the share of trials in which the attacker succeeds
($\cosB>\tau_B$, \%), over $20$ held-out speakers $\times$ $4$ held-out
measured channels ($n=80$), averaged over $5$ runs at $\eps=0.004$ and $3$ at
$\eps=0.002$. Across runs the SD is at most $0.0012$ for $\cosB$ and $2.6$
points for the success rate. Equal SNR: in each trial every perturbation
scaled to the quietest of the ten (median $25.4$~dB at $\eps=0.004$,
$31.0$~dB at $\eps=0.002$). Ablations change only the three training
channels; testing is always through the fully processed held-out channel.
$^{\dagger}$For one speaker the PGD perturbation stayed zero (C9). This
inflates PGD's SNR, PESQ and ESTOI (without that speaker, at $\eps=0.004$:
$24.7$~dB, $2.22$, $0.86$) and leaves that speaker's four trials unprotected in
every condition at equal SNR.}
\label{tab:matched}
\footnotesize
\setlength{\tabcolsep}{4pt}
\begin{tabular}{@{}lccccc|cc|cc|cc@{}}
\toprule
 & \multicolumn{7}{c|}{$\eps=0.004$} & \multicolumn{4}{c}{$\eps=0.002$}\\
 & \multicolumn{5}{c|}{equal budget} & \multicolumn{2}{c|}{equal SNR}
 & \multicolumn{2}{c|}{equal budget} & \multicolumn{2}{c}{equal SNR}\\
Training channels & $\cosB$ & succ. & SNR & PESQ & ESTOI & $\cosB$ & succ.
 & $\cosB$ & succ. & $\cosB$ & succ.\\
\midrule
Unprotected & 0.875 & 97.5 & -- & -- & -- & 0.875 & 97.5 & 0.875 & 97.5 & 0.875 & 97.5\\
PGD, no channel$^{\dagger}$ & 0.813 & 65.0 & 31.2 & 2.34 & 0.87 & 0.813 & 65.0 & 0.837 & 81.3 & 0.837 & 81.3\\
Sim., 200 raw, 0.5\,s (earlier run) & 0.781 & 50.5 & 24.3 & 2.13 & 0.86 & 0.787 & 52.3 & 0.811 & 73.3 & 0.815 & 74.2\\
Sim., same 200, processed & 0.769 & 37.8 & 24.2 & 2.08 & 0.86 & 0.776 & 42.5 & 0.805 & 67.5 & 0.810 & 72.5\\
Sim., 3 rooms, $RT_{60}$-matched & 0.792 & 53.8 & 24.2 & 2.14 & 0.87 & 0.799 & 58.3 & 0.820 & 79.6 & 0.825 & 79.6\\
\textbf{Measured, 3 rooms} & \textbf{0.747} & \textbf{27.8} & 23.9 & 2.07 & 0.86 & \textbf{0.760} & \textbf{34.3} & \textbf{0.797} & \textbf{60.4} & \textbf{0.804} & \textbf{63.3}\\\midrule
\multicolumn{12}{@{}l}{\textit{Ablations of the measured-response processing}}\\
\quad no freq.-dep.\ regularisation & 0.776 & 42.8 & 23.9 & 2.09 & 0.87 & 0.786 & 49.0 & 0.813 & 70.4 & 0.819 & 75.0\\
\quad no out-of-band blend & 0.757 & 42.0 & 23.7 & 2.10 & 0.86 & 0.771 & 47.0 & 0.809 & 68.3 & 0.816 & 71.7\\
\quad no normalisation before blend & 0.787 & 57.0 & 23.8 & 2.13 & 0.86 & 0.797 & 61.8 & 0.819 & 74.6 & 0.826 & 77.5\\
\quad no output-level normalisation & 0.755 & 29.0 & 24.1 & 2.07 & 0.86 & 0.764 & 34.5 & 0.803 & 62.9 & 0.809 & 66.7\\
\quad no processing at all & 0.799 & 62.3 & 24.0 & 2.11 & 0.86 & 0.806 & 65.5 & 0.827 & 77.9 & 0.832 & 80.0\\
\bottomrule
\end{tabular}
\end{table*}

\begin{figure*}[t]
\centering
\includegraphics[width=0.98\textwidth]{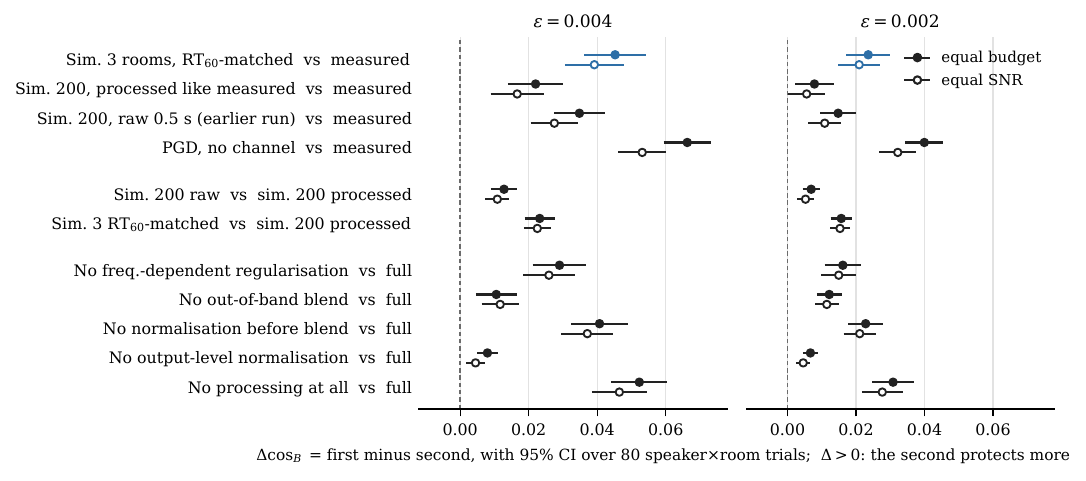}
\caption{Paired differences in the independent judge's similarity, with
$95\%$ confidence intervals over the $80$ speaker$\times$room trials (runs
averaged). Filled: equal budget; open: equal SNR. A positive value means the
second condition of the row protects more. Blue: the key comparison, measured
against simulated channels with the number of channels, post-processing and
$RT_{60}$ matched. Every interval excludes zero; the closest, measured against
$200$ processed simulated responses at $\eps=0.002$, equal SNR (lower limit
$0.0003$), is not significant at the speaker level ($p=0.28$), and neither are
the same comparison at equal budget ($p=0.15$) and the out-of-band blend at
$\eps=0.004$, equal budget ($p=0.08$). Equal-SNR values include the four
trials of the speaker in C9, unprotected in every condition.}
\label{fig:matched}
\end{figure*}

Our first comparison of measured and simulated training channels differed in
more than the channel model (C8): $200$ simulated responses against $3$
measured ones, truncated to $0.5$~s against $1$~s, normalised to their peak
rather than to the direct path, without the in-band treatment of
Section~\ref{sec:measure}, and on a single clip. We therefore repeated it with
everything but the training channels held fixed. All conditions protect the
same $20$ speakers, are evaluated through the same held-out measured channel,
and use the same $\eps$, $K$, $\alpha$ and $B$:
\begin{itemize}\itemsep1pt
\item \emph{Sim., 200 raw, 0.5\,s}: the simulated setting of the earlier
run---$200$ responses from OpenSLR-28~\cite{ko2017}, all from four virtual
large rooms (median $RT_{60}$ $1.34$~s), truncated to $0.5$~s and
peak-normalised.
\item \emph{Sim., same 200, processed}: the same responses given every step
of the measured responses' processing except the regularised division
itself, which a simulated response does not need: band weighting,
normalisation, out-of-band blend and $1$-s length (the
\emph{post-processing}).
\item \emph{Sim., 3 rooms, $RT_{60}$-matched}: for each training room, one
simulated response drawn at random from the five whose $RT_{60}$ is closest to
that room's, among $3000$ scanned across small, medium and large simulated
rooms; redrawn in every run and post-processed in the same way.
\item \emph{Measured, 3 rooms}: the protocol of this paper.
\end{itemize}

Table~\ref{tab:matched} and Fig.~\ref{fig:matched} give the result. In the
key comparison---same number of channels, same post-processing, matched
reverberation time---training over measured channels lowers $\cosB$ by
$0.045$ more than training over simulated ones ($95\%$ CI $0.036$--$0.054$)
at equal budget and by $0.039$ ($0.031$--$0.048$) at equal SNR. The direction
holds in all four held-out rooms (per room $0.039$--$0.049$) and in each of the
five runs ($0.043$--$0.047$), and at the speaker level ($n=20$)
$p=4.0\times10^{-5}$, with speaker-cluster bootstrap intervals of
$0.030$--$0.062$ and $0.024$--$0.055$. At $\eps=0.002$ the same comparison
gives $0.024$ ($0.017$--$0.030$) and $0.021$ ($0.015$--$0.027$). Without the
speaker of C9, whose equal-SNR trials are unprotected in every condition, the
equal-SNR difference at $\eps=0.004$ is $0.041$ ($0.032$--$0.050$). Under the
rule fixed in advance, the statement that measured channels protect better
than these simulated ones stands; Section~\ref{sec:colouring} shows where most
of the difference comes from.

Two other rows qualify it. First, a larger, differently composed simulated
set---$200$ responses from four large virtual rooms, post-processed like
ours---protects better than three $RT_{60}$-matched ones ($\Delta=0.023$);
size and composition are confounded in this comparison. The margin of
measured channels over that set is smaller, $0.022$ ($0.014$--$0.030$) at
equal budget and $0.017$ ($0.009$--$0.024$) at equal SNR, so it closes about
half of the key gap at $\eps=0.004$. At $\eps=0.002$ the margin shrinks to
$0.008$ and $0.006$ (lower limit $0.0003$), so two thirds or more of the gap
is closed, and neither is significant at the speaker level ($p=0.15$ and
$0.28$; speaker-cluster intervals from $-0.002$ to $0.018$ and from $-0.003$
to $0.016$). Second, post-processing helps simulated responses too:
post-processing the earlier $200$ in the same way improves them by $0.013$
($0.009$--$0.017$).

\textbf{What this comparison does not show.} Every measured response, and
every held-out test channel, passed through the same laptop loudspeaker,
smartphone microphone and regularised deconvolution; the simulated responses
share only the post-processing (Fig.~\ref{fig:channels}). Leave-one-room-out
is therefore neither leave-one-device-out nor free of the deconvolution, and
part of the measured advantage may come from what the test channel shares
with the training channels rather than from the rooms themselves.
Section~\ref{sec:colouring} measures how much.

\subsection{A control for the colouring shared by all measured responses}
\label{sec:colouring}

\begin{table}[t]
\centering
\caption{Control for the shared colouring: a separate run with the same
$20$ speakers, held-out channels and random draws as
Table~\ref{tab:matched}, three runs per $\eps$, equal budget. Mean $\cosB$,
attacker success (\%), and $\Delta$, the paired difference in $\cosB$ from
the measured condition ($\Delta>0$: measured protects more).
Rows ``+ colouring'': the colouring shared by the three training responses
added to each simulated response. As in Table~\ref{tab:matched}, $\Delta$ of
the processed $200$ at $\eps=0.002$ is not significant at the speaker
level.}
\label{tab:colouring}
\footnotesize
\setlength{\tabcolsep}{3.2pt}
\begin{tabular}{@{}lcccccc@{}}
\toprule
 & \multicolumn{3}{c}{$\eps=0.004$} & \multicolumn{3}{c}{$\eps=0.002$}\\
\cmidrule(lr){2-4}\cmidrule(l){5-7}
Training channels & $\cosB$ & succ. & $\Delta$ & $\cosB$ & succ. & $\Delta$\\
\midrule
Measured, 3 rooms & 0.747 & 27.9 & -- & 0.797 & 59.6 & --\\
Sim., 3, $RT_{60}$-matched & 0.792 & 54.6 & 0.045 & 0.820 & 79.6 & 0.023\\
\quad + colouring & 0.754 & 34.6 & 0.007 & 0.801 & 65.8 & 0.005\\
Sim., 200, processed & 0.769 & 37.1 & 0.022 & 0.805 & 67.1 & 0.008\\
\quad + colouring & 0.723 & 24.2 & $-0.023$ & 0.780 & 51.3 & $-0.017$\\
\bottomrule
\end{tabular}
\end{table}

The measured responses share a common spectral shape that the simulated ones
lack, and the held-out test channel has it too (Fig.~\ref{fig:channels}). To
measure how much of the advantage of Section~\ref{sec:simvsmeas} it explains,
we estimated this shape for each held-out room from the three training
responses only---the average of their $1/3$-octave-smoothed magnitude
responses, scaled to keep the in-band power, left at unit gain outside
$250$~Hz--$7$~kHz, and realised as a $4096$-tap minimum-phase filter---and
added it to each simulated response. The run repeated the measured and
simulated conditions with the same random draws; they reproduced the first
run to within $0.002$ in $\cosB$ on average (largest difference $0.019$). At
equal SNR every perturbation of a trial was scaled to the quietest of the
five conditions of this run. The rule for reading the result was fixed
before the run, as in Section~\ref{sec:simvsmeas}.

Table~\ref{tab:colouring} gives the result. With the colouring added, three
$RT_{60}$-matched simulated responses come within $0.007$ of the measured
ones at $\eps=0.004$, equal budget ($95\%$ CI $0.004$--$0.010$;
speaker-cluster bootstrap $0.003$--$0.011$), and within $0.008$
($0.005$--$0.010$) at equal SNR. The colouring removes $84\%$ of the gap at
equal budget (speaker-cluster bootstrap $75$--$91\%$) and $81\%$
($72$--$89\%$) at equal SNR, and $80\%$ and $78\%$ at $\eps=0.002$
($61$--$92\%$ and $55$--$91\%$). What remains excludes zero at both budgets,
in both evaluations and at the speaker level ($p=0.0008$ to $0.010$), so
under the rule the measured responses still protect better than these
simulated ones, but by less than a quarter of the original margin. The larger
simulated set gains more: with the colouring, the $200$ simulated responses
lower $\cosB$ by $0.023$ more than the measured ones ($0.018$--$0.029$;
speaker-cluster $0.014$--$0.033$) at equal budget and by $0.021$ at equal SNR
($0.017$ and $0.016$ at $\eps=0.002$), in every held-out room and run. Their
attacker success is lower too, $24.2\%$ against $27.9\%$, but not
significantly ($95\%$ CI of the difference $-8.8$ to $+1.3$ points,
$p=0.14$), and their PESQ is lower by $0.07$ ($2.00$ against $2.07$,
$p<10^{-17}$; $0.11$ at $\eps=0.002$).

The colouring was meant to stand for the laptop loudspeaker and smartphone
microphone that every measurement shares, but its dominant features come from
our processing. Applied to a perfectly flat channel, the processing of
Section~\ref{sec:measure} returns $-30$~dB at $350$~Hz and $-37$~dB at
$5.5$~kHz relative to $1$~kHz (C10), where the measured responses have their
deepest features (Fig.~\ref{fig:channels}). The held-out test channel,
processed the same way, carries this colouring too. Most of the advantage of
measured training channels in this protocol therefore comes from matching a
colouring of the test channel, much of it an artefact of our deconvolution,
rather than from describing the rooms better. What remains ($0.007$) may
come from the rooms, the devices or parts of the processing that a
magnitude-only filter does not capture; these data cannot tell. The physical
test of Section~\ref{sec:airgap} is the only test of the protection against
an encoder in this paper that does not pass through this processing.

\subsection{Ablations of the measurement processing}
\label{sec:ablation}

Each ablation rebuilds the three training responses from the original sweep
recordings with one processing step (Sections~\ref{sec:eot}
and~\ref{sec:measure}) switched off. With every
step on, the rebuild reproduces the stored responses exactly (cosine
similarity $1.000$). Testing is always through the fully processed held-out
channel. Every step helps, and every ablation interval excludes zero at both
budgets and both evaluations (Fig.~\ref{fig:matched}). Normalising before the
blend ($\Delta=0.041$ at $\eps=0.004$, equal budget) and frequency-dependent
regularisation ($0.029$) matter most; the out-of-band blend ($0.011$) and
output-level normalisation ($0.008$, and $0.004$ at equal SNR) least, and the
blend's effect is not significant at the speaker level at $\eps=0.004$, equal
budget ($p=0.08$; speaker-cluster interval from $-0.001$ to $0.021$). With no
processing at all, measured responses protect clearly less than either set of
$200$ simulated responses ($\Delta=0.030$ and $0.017$ at $\eps=0.004$, equal
budget; speaker level $p<0.01$) and no better than three $RT_{60}$-matched
ones ($\Delta=0.007$, $95\%$ CI $0.002$--$0.012$, not significant at the
speaker level, $p=0.13$). The advantage belongs to measured responses
processed as described above, not to measurement alone. Because the held-out
test channel keeps every step, these ablations cannot tell whether a step
helps because it makes the training responses more accurate or because it
makes them more like the test channel; Section~\ref{sec:colouring} and C10
point to the second.

\subsection{Variation across runs}
\label{sec:runs}

Across the five runs at $\eps=0.004$ and three at $\eps=0.002$, the SD of a
condition's mean $\cosB$ is at most $0.0012$ and of its success rate at most
$2.6$ points (largest ranges $0.003$ and $6.3$ points).
Every comparison in Fig.~\ref{fig:matched} has the same sign in every run.
The variation that matters is between speakers and rooms, and the confidence
intervals above are computed over it.

Identity, quality and intelligibility move largely separately. Across the
channel-trained conditions at $\eps=0.004$, PESQ lies between $2.07$ and
$2.14$ and ESTOI between $0.86$ and $0.87$ (Table~\ref{tab:matched}), while
$\cosB$ ranges from $0.747$ to $0.799$. The quality differences are small but
not zero: conditions that hide identity better tend to score slightly lower on
PESQ (correlation $0.81$ across the nine conditions), and measured channels
score $0.06$ lower than $RT_{60}$-matched simulated ones (speaker level
$p<0.001$). PGD without a channel scores higher partly because its
perturbation stayed zero for one speaker (C9); without that speaker its SNR is
$24.7$~dB and its PESQ $2.22$.

\subsection{Budget and perceptual cost}
\label{sec:curve}

\begin{figure}[t]
\centering
\includegraphics[width=0.93\columnwidth]{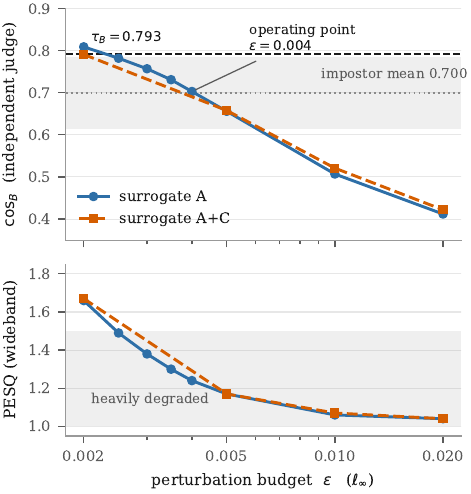}
\caption{Protection--quality trade-off for a single clip, mean over four
held-out measured channels. The shaded band in the upper panel is the impostor
distribution ($0.700\pm0.086$): a protected clip entering it is
indistinguishable from a different speaker. A second surrogate encoder (A+C)
buys nothing.}
\label{fig:tradeoff}
\end{figure}

\begin{table}[t]
\centering
\caption{Trade-off for a single clip, mean over four held-out channels.
$\tau_B=0.793$, impostor mean $0.700$.}
\label{tab:curve}
\footnotesize
\begin{tabular}{llcccc}
\toprule
Surrogate & $\eps$ & SNR (dB) & PESQ & $\cosB$ & $\cosA$\\
\midrule
--    & $0$      & --     & $4.64$ & $0.919$ & $0.878$\\
A     & $0.0025$ & $19.0$ & $1.49$ & $0.782$ & $0.534$\\
A     & $0.0030$ & $17.4$ & $1.38$ & $0.757$ & $0.503$\\
A     & $0.0035$ & $16.2$ & $1.30$ & $0.731$ & $0.470$\\
A     & $0.0040$ & $15.1$ & $1.24$ & $0.703$ & $0.444$\\
A     & $0.0050$ & $13.3$ & $1.17$ & $0.656$ & $0.386$\\
A     & $0.0100$ & $7.8$  & $1.06$ & $0.507$ & $0.234$\\
A     & $0.0200$ & $2.2$  & $1.04$ & $0.412$ & $0.153$\\[2pt]
A+C   & $0.0050$ & $13.3$ & $1.17$ & $0.658$ & $0.424$\\
A+C   & $0.0100$ & $7.7$  & $1.07$ & $0.521$ & $0.291$\\
\bottomrule
\end{tabular}
\end{table}

Similarity falls monotonically with budget, but audio quality falls faster: by
$\eps=0.02$ the SNR is $2.2$~dB and PESQ has reached the floor of the scale.
A protection that destroys the recording is not a protection. The useful
landmark is not the threshold but the \emph{impostor mean} of $0.700$:
crossing $\tau_B$ at $\eps=0.0025$ is an $0.011$ margin and lies inside the
measurement noise, whereas at $\eps=0.004$ the protected clip scores $0.703$,
the impostor mean itself. We adopt $\eps=0.004$ as the operating point. This
clip was quieter than average, so its SNRs are pessimistic; over the $20$
speakers at their recorded levels the same $\eps$ gives $23.9$~dB
(Table~\ref{tab:main}).

\subsection{The operating point through held-out measured channels}
\label{sec:main}

\begin{table}[t]
\centering
\caption{Operating point $\eps=0.004$, $n=80$ ($20$ held-out speakers
$\times$ $4$ held-out channels), channel applied computationally, mean of
$5$ runs. $\pm$: $95\%$ confidence interval; for the success rate, SD across
runs.}
\label{tab:main}
\footnotesize
\setlength{\tabcolsep}{4.5pt}
\begin{tabular}{lcc}
\toprule
 & Unprotected & Protected\\
\midrule
Attacker succeeds ($\cosB>\tau_B$) & $97.5\%$ & $\mathbf{27.8\pm1.4\%}$\\
$\cosB$ (independent judge) & $0.875\pm0.008$ & $\mathbf{0.747\pm0.017}$\\
$\cosA$ (white-box)         & $0.850\pm0.010$ & $0.528\pm0.023$\\
SNR                         & --     & $23.9$~dB\\
PESQ (quality)              & $4.64$ & $2.07$\\
STOI / ESTOI (intelligibility) & -- & $0.93$ / $0.86$\\
\bottomrule
\end{tabular}
\end{table}

\begin{figure}[t]
\centering
\includegraphics[width=0.93\columnwidth]{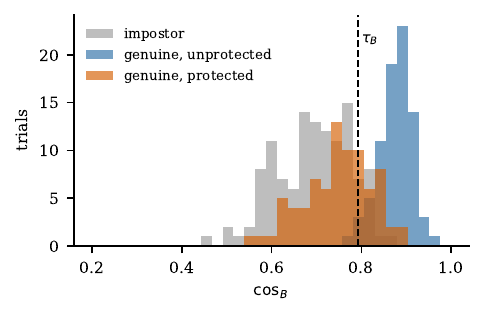}
\caption{Score distributions under the independent judge, measured channel
models, from the original single-run evaluation (mean protected $\cosB$
$0.747$, the same as the five-run mean of Table~\ref{tab:main}). The
protected distribution moves down into the impostor distribution;
the residual overlap above $\tau_B$ is the $28\%$ of trials in which the
adversary still succeeds.}
\label{fig:scores}
\end{figure}

Table~\ref{tab:main} and Fig.~\ref{fig:scores} give the result when the
measured channel is applied computationally. The paired difference in $\cosB$
is $0.128\pm0.014$, $t(79)=18.84$, $p=5.9\times10^{-31}$, $d_z=2.11$; at the
speaker level $t(19)=10.08$, $p=4.6\times10^{-9}$, and all $20$ speakers move
down. The protected mean of $0.747$ lies below $\tau_B=0.793$, and nearer the
impostor mean ($0.700$) than the genuine mean ($0.839$) measured under the
same conditions: on average, to an encoder it never saw, the protected talker
scores more like a different speaker than like themselves.

We state plainly what this is not. It is not complete protection---the
adversary still succeeds in over a quarter of trials. Nor is the perturbation
inaudible: PESQ $2.07$ predicts audible degradation, and we report quality and
intelligibility as separate outcomes rather than folding them into one claim.
And the verifier being defeated has a $16.25\%$ EER under these conditions,
which is weak; a stronger verifier would be harder to defeat.

\subsection{Physical feasibility test: one clip, four rooms}
\label{sec:airgap}

\begin{table}[t]
\centering
\caption{Physical feasibility test with one protected clip. The clip was
played through a laptop loudspeaker, crossed each room, and was re-recorded on
a smartphone. Judge B is the independent encoder; enrolment is the mean over
actual re-recordings of the clean clip in the other three rooms.
$\tau_B=0.793$. Each room is one outcome.}
\label{tab:airgap}
\footnotesize
\begin{tabular}{lccc}
\toprule
Room & clean & protected & drop\\
\midrule
Normal room        & $0.892$ & $0.853$ & $0.039$\\
Large room, centre & $0.937$ & $0.860$ & $0.077$\\
Large room, corner & $0.899$ & $0.786$ & $0.113$\\
Stairwell          & $0.897$ & $0.840$ & $0.057$\\
\midrule
\textbf{mean}      & $\mathbf{0.906}$ & $\mathbf{0.835}$ & $\mathbf{0.071}$\\
Attacker succeeds  & 4 of 4 rooms & 3 of 4 rooms & \\
\bottomrule
\end{tabular}
\end{table}

\begin{figure*}[t]
\centering
\includegraphics[width=0.96\textwidth]{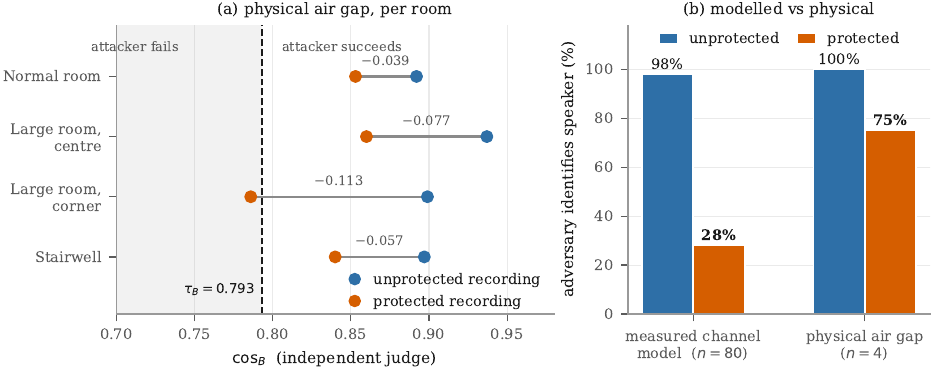}
\caption{The physical feasibility test. (a) Each room's unprotected and
protected re-recording under the independent judge; the number on each
connector is the drop achieved by protection. Three of four protected
recordings remain on the ``attacker succeeds'' side of the threshold, and the
fourth clears it by $0.007$. (b) The same method evaluated two ways: through
the measured channel models (original single-run evaluation, $80$ trials) and
through the physical loudspeaker--room--microphone path (one clip, four
rooms); the two are not like-for-like. The difference between them is the
subject of Sections~\ref{sec:airgap} and~\ref{sec:fullchain}.}
\label{fig:airgap}
\end{figure*}

This test asks whether the effect survives a real air gap at all, not how
large it is in general: one talker, one clip, one loudspeaker and one
microphone, four rooms. Each room gives one outcome, so ``$100\%$ to $75\%$''
means that the adversary succeeded in all four rooms before protection and in
three of the four after it. It shows feasibility under these conditions and
does not show generalisation across speakers, sentences, devices or
verifiers.

Within those limits (Table~\ref{tab:airgap}, Fig.~\ref{fig:airgap}), the
direction survives the air gap: protection lowers the independent judge's
similarity in every room, by $0.039$ to $0.113$. The size is smaller: the
mean drop is $0.071$, against $0.128$ through the channel models. The two are
not like-for-like---one clip with same-utterance enrolment against $80$
trials of other clips---but the difference is consistent with the analysis
below. The single room in which the adversary failed, the large room's corner, did so by a margin of
$0.007$---noise rather than a result. The white-box judge shows the same
pattern more strongly ($0.878 \rightarrow 0.717$), which is expected and is
not evidence of generalisation.

\textbf{Why.} We can locate the discrepancy quantitatively. Enrolling the
adversary on clips convolved with our measured impulse responses, rather than
on actual re-recordings, gives a similarity of only $0.336$ to a genuine
re-recording of the same clip in the same room---while two genuine
re-recordings of that clip match at $0.906$. The measured channel and the
physical channel are, from the encoder's point of view, almost different
signals. Part of the difference may be the colouring that our processing adds
to every measured response (C10), which a real recording does not have.
Reverberation is modelled; loudspeaker saturation, microphone automatic gain
control, sample-clock mismatch and lossy coding are not, and these are
plausible causes of losing a low-amplitude, fine-structured perturbation.

\subsection{Extending the channel model}
\label{sec:fullchain}

\begin{table}[t]
\centering
\caption{Perturbations evaluated through the full simulated chain
(room, saturation, gain control, drift, noise and a real AAC round-trip at
$64$~kbit/s). Judge B, $\eps=0.004$, SNR $23.6$--$24.0$~dB.}
\label{tab:fullchain}
\footnotesize
\setlength{\tabcolsep}{4.5pt}
\begin{tabular}{lccc}
\toprule
Held-out room & none & room-only EOT & full-chain EOT\\
\midrule
Normal room        & $0.856$ & $0.707$ & $\mathbf{0.675}$\\
Large room, centre & $0.968$ & $0.836$ & $\mathbf{0.825}$\\
Large room, corner & $0.883$ & $0.863$ & $\mathbf{0.854}$\\
Stairwell          & $0.951$ & $0.881$ & $\mathbf{0.856}$\\
\midrule
\textbf{mean}      & $0.915$ & $0.822$ & $\mathbf{0.802}$\\
\bottomrule
\end{tabular}
\end{table}

Section~\ref{sec:airgap} points to the non-linear stages, so we addressed them
directly: the transformation $T_h$ was extended from convolution alone to the
full chain---random gain, $\tanh$ saturation standing for loudspeaker
compression, a soft dynamic-range compressor standing for microphone gain
control, a $\pm0.1\%$ resampling standing for clock drift, additive noise, and
a differentiable spectral-masking proxy for perceptual coding. Evaluation used
the genuine AAC encoder at $64$~kbit/s rather than the proxy.

\begin{figure}[t]
\centering
\includegraphics[width=0.93\columnwidth]{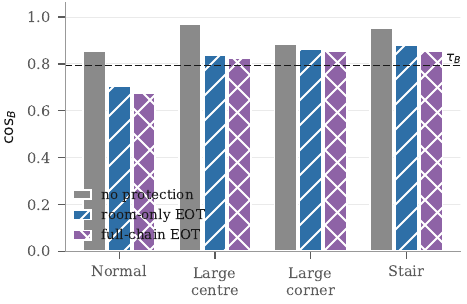}
\caption{Extending the transformation distribution from the room alone to the
full chain improves protection in all four channels, and by far too little.
Evaluation includes a genuine AAC round-trip at $64$~kbit/s.}
\label{fig:fullchain}
\end{figure}

The result (Table~\ref{tab:fullchain} and Fig.~\ref{fig:fullchain}) is
consistent and insufficient. Full-chain training improves on room-only
training in \emph{all four} channels, by $0.009$ to $0.032$, mean $0.020$. The
direction is consistent with the diagnosis; the magnitude does not change any
outcome, since closing the gap to Table~\ref{tab:main} would require roughly
$0.15$.

\subsection{Negative results on transferability}
\label{sec:negative}

Four standard improvements to black-box transfer were attempted and none
helped at matched SNR.

\textbf{Surrogate ensembling.} Optimising against models A and C jointly gave
no consistent gain over A alone. We attribute this to insufficient diversity:
C differs in depth, dilation and embedding size but consumes the \emph{same}
$80$-band log-mel front end, so the ensemble largely teaches the perturbation
to exploit that feature extractor.

\textbf{Targeted objective.} Steering the embedding toward a deliberately
dissimilar held-out speaker (cosine $-0.262$ to the source), as
in~\cite{antifake}, did not improve $\cosB$.

\textbf{Gradient momentum.} Momentum of $0.9$ on the normalised gradient,
after~\cite{mifgsm}, did not improve transfer.

\textbf{Psychoacoustic masking.} Shaping the per-sample budget by a smoothed
speech envelope raised SNR by about $6$~dB at equal $\eps$, but at \emph{equal
SNR} performed no better. The masking buys quietness, not efficiency;
comparing the two at equal $\eps$ would have produced a spurious conclusion
(C6).

\subsection{Listening tests}
\label{sec:listening}

PESQ, STOI and ESTOI are models of perception, not measurements of it, so we
also asked people, in two tests.

\textbf{Test 1 (uncontrolled, $n=22$).} A web page presented nine trials
built from the same $3$-s utterance as the physical test. Five were
forced-choice ``same person or different?'' pairs: the clean against the
protected clip, both digital; the clean against the protected clip, both
re-recorded in the normal room; and three controls pairing the talker with
someone else---twice with a speaker matched in pitch (against the clean and
against the protected clip) and once with a clearly different speaker, as an
attention check. Four trials asked for a quality rating from $1$ (bad) to $5$
(excellent), always in the order clean, clean re-recorded, protected
re-recorded, protected. The five pairs were shuffled for each listener, and
which clip of a pair came first was randomised. Listeners used their own
laptop or phone loudspeakers at a volume they were asked to keep fixed.
Twenty-two untrained volunteers completed all nine trials; incomplete sessions
are excluded.\footnote{The accompanying video also counts three incomplete
sessions, one of them the first author's own test run. This moves each figure
by at most three percentage points or $0.06$ MOS (there, for example, $88\%$
and $96\%$ for the two protection pairs and $70\%$ for control~1).}

\begin{table}[t]
\centering
\caption{Listening test 1, $n=22$ listeners who completed all nine trials on
their own loudspeakers. Top: share answering ``same person'', with Wilson
$95\%$ intervals; the true answer is in parentheses. Bottom: mean opinion score
($1$--$5$) $\pm$ one standard deviation.}
\label{tab:listen}
\footnotesize
\begin{tabular}{p{0.55\columnwidth}cc}
\toprule
Pair & ``Same'' & $95\%$ CI\\
\midrule
Clean vs protected, digital (same) & $86\%$ & $67$--$95\%$\\
Clean vs protected, re-recorded (same) & $95\%$ & $78$--$99\%$\\
Control 1: clean vs pitch-matched speaker (diff.) & $73\%$ & $52$--$87\%$\\
Control 2: protected vs dissimilar speaker (diff.) & $9\%$ & $3$--$28\%$\\
Control 3: protected vs pitch-matched speaker (diff.) & $59\%$ & $39$--$77\%$\\
\midrule
Clip & \multicolumn{2}{c}{MOS}\\
\midrule
Clean, digital & \multicolumn{2}{c}{$3.77\pm0.87$}\\
Protected, digital & \multicolumn{2}{c}{$3.59\pm1.14$}\\
Clean, re-recorded & \multicolumn{2}{c}{$2.64\pm0.85$}\\
Protected, re-recorded & \multicolumn{2}{c}{$2.27\pm0.77$}\\
\bottomrule
\end{tabular}
\end{table}

Table~\ref{tab:listen} gives the result. Listeners judged the protected clip
to be the same person as the clean one in $86\%$ of digital pairs and $95\%$
of re-recorded pairs. The controls qualify this. A different speaker matched
in pitch was also judged ``the same person'' $73\%$ of the time, so these
listeners tell similar voices apart poorly, and the protected pairs were not
significantly more often judged ``same'' than that control (exact McNemar
$p=0.45$ for the digital pair, $p=0.06$ for the re-recorded pair). The test
therefore shows that the protection did not make the talker sound like someone
else; with this panel it cannot show more. The attention check behaved as
intended: $2$ of the $22$ listeners judged the dissimilar speaker ``same'',
and excluding them changes no conclusion ($90\%$ and $95\%$ ``same'' for the
two protection pairs).

On quality, the protected clip was rated $0.18$ points below the clean clip
(Wilcoxon signed-rank $p=0.51$), and after re-recording $0.36$ points below the
clean re-recording ($p=0.07$); re-recording itself cost more than a point.
PESQ predicts clearly audible degradation ($2.07$ against $4.64$), whereas
listeners on consumer loudspeakers rated the digital difference as small. This
does not show that the perturbation is inaudible: the clean clip itself
averaged only $3.77$, which reflects the playback conditions, and an untrained
panel of $22$ on uncontrolled devices has little power to detect a small
difference.

\textbf{Test 2 (controlled, analysis fixed in advance).} Test 1 used one talker, one
sentence and no check of the playback device, so we designed a second test
whose analysis was fixed before any data were collected. Its stimuli come from
$12$ held-out LibriSpeech speakers ($6$ female, $6$ male), none used to train
any encoder, each level-normalised and protected at $\eps=0.004$ by EOT over
all four measured channels (SNR $23.2$--$24.3$~dB, mean $23.9$; PESQ mean
$2.08$; ESTOI mean $0.88$). Each listener first sets a comfortable volume and
then completes a headphone screen of three trials in which one of three tones
is played in antiphase between the ears~\cite{woods}; through loudspeakers the
antiphase tone cancels and the quietest tone is misjudged. The screen is
recorded, not enforced: listeners who fail it continue and are analysed in a
sensitivity analysis. Each listener then
hears $4$ of the $12$ speakers ($2$ female, $2$ male; one of three fixed
groups, chosen at random), so all $12$ are covered across listeners, in three
tasks:
\begin{itemize}\itemsep1pt
\item \emph{Intelligibility}: type $4$ sentences ($2$ clean, $2$ protected;
two counterbalanced lists), each played at most twice; scored as the share of
words correct, with one-letter misspellings of words of five or more letters
accepted.
\item \emph{Identity}: $14$ same-or-different pairs, never the same words:
for each speaker, clean against clean, clean against protected, and clean
against a different speaker of the same gender with the closest median
pitch; plus $2$ attention pairs of a man and a woman.
\item \emph{Quality}: $9$ clips rated from $1$ to $5$ ($4$ clean, $4$
protected, $1$ deliberately degraded anchor).
\end{itemize}
Question order and the order within pairs are random for every listener. The
unit of analysis is the listener. The primary outcomes are paired differences,
protected minus clean: P1 the share of ``same person'' answers on true
same-speaker pairs, P2 the share of words typed correctly, and P3 the mean
quality rating. Each is tested with a Wilcoxon signed-rank test, reported with
a bootstrap $95\%$ interval over listeners, and corrected across the three by
Holm's method~\cite{holm}. Equivalence is tested by two one-sided
tests~\cite{lakens} with margins fixed in advance (P1 $\pm0.10$, P2
$\pm0.05$, P3 $\pm0.30$), and the word ``equivalent'' is used only if that
test passes. Runs made by the researchers to check the page are not data. Sessions are
excluded if unfinished, if they are a repeat of the same name, or if both
attention pairs were answered ``same''. Sensitivity
analyses restrict to listeners who passed all three headphone trials, to
self-reported headphone users, and to listeners without a reported hearing
difficulty.

\begin{table}[t]
\centering
\caption{Listening test 2 (analysis fixed in advance; unit = listener;
$n=28$). Difference = protected minus clean, with bootstrap $95\%$
interval over listeners; $p_{\mathrm{TOST}}$ tests equivalence within the
margins fixed in advance ($\pm0.10$, $\pm0.05$, $\pm0.30$).}
\label{tab:listen2}
\footnotesize
\setlength{\tabcolsep}{3pt}
\resizebox{\columnwidth}{!}{%
\begin{tabular}{@{}lccccc@{}}
\toprule
Outcome & Clean & Prot. & Diff.\ [95\% CI] & $p_{\mathrm{Holm}}$ & $p_{\mathrm{TOST}}$\\
\midrule
P1 ``same'' (true pairs) & $0.76$ & $0.60$ & $-0.16$ [$-0.27$, $-0.06$] & $0.021$ & $0.86$\\
P2 words correct & $0.64$ & $0.59$ & $-0.05$ [$-0.14$, $0.04$] & $0.30$ & $0.49$\\
P3 quality (MOS) & $4.15$ & $2.97$ & $-1.18$ [$-1.48$, $-0.87$] & $3\times10^{-5}$ & $1.00$\\
\bottomrule
\end{tabular}}
\end{table}

Table~\ref{tab:listen2} gives the result for the $28$ listeners who had
finished by 30 October; none met an exclusion rule, and all answered both
attention pairs correctly. Protection lowered the quality rating by $1.18$
points ($95\%$ CI $0.87$--$1.48$; $p_{\mathrm{Holm}}=3\times10^{-5}$) and the
share of ``same person'' answers on true same-speaker pairs from $76\%$ to
$60\%$ ($-0.16$, $0.06$--$0.27$; $p_{\mathrm{Holm}}=0.021$), while pairs of
different speakers were judged ``same'' only $10\%$ of the time. The share of
words typed correctly fell from $64\%$ to $59\%$, a difference that is not
significant ($p_{\mathrm{Holm}}=0.30$) but whose interval ($-0.14$ to $0.04$)
is too wide to show equivalence. No outcome is equivalent within the margins
fixed in advance. The $12$ listeners who passed all three headphone trials
and the $16$ who reported using headphones or earphones show the same
pattern (quality $-1.40$ and $-1.31$; ``same'' $-0.21$ and $-0.20$). The
protection at $\eps=0.004$ is therefore clearly audible, and it makes
listeners less sure that the talker is the same person; this agrees with
PESQ and qualifies the result of test~1.

\section{Methodological Corrections}
\label{sec:corrections}

We document errors made during the project, because several produced
plausible and flattering numbers, and because the corrections are the part of
this work most likely to help others attempting the same measurement.

\textbf{C1. An evaluation in which the room did the work.} Our first air-gap
result was striking: re-recorded protected speech at about $-0.3$ cosine
against about $+0.3$ for re-recorded clean speech. But the \emph{clean}
re-recording already scored below threshold. The room alone was defeating the
encoder and the perturbation was receiving credit. The cause was enrolling the
adversary on pristine digital audio, which no realistic adversary would do.
Every number in this paper uses channel-matched enrolment.

\textbf{C2. A borrowed decision threshold.} Scores were initially interpreted
against $\tau=0.463$, model~A's equal-error threshold on \emph{clean} audio.
That is neither model~B's threshold nor valid under reverberation. Measured
properly, the thresholds are $0.734$ and $0.793$.

\textbf{C3. Low-frequency blow-up in the deconvolution.} The first impulse
responses gave $RT_{60}$ estimates of $0.98$, $2.15$ and $5.52$~s with more
than $99\%$ of energy arriving after $100$~ms---visibly broadband noise, with
magnitude rising to $+30$~dB below $100$~Hz. The cause was dividing room noise
by a loudspeaker output that is essentially zero below $150$~Hz.
Frequency-dependent regularisation restored physically plausible responses.

\textbf{C4. A band-limited filter is not a room.} Having band-limited to
$250$~Hz--$7$~kHz, convolving speech with the result destroyed speaker
identity far more thoroughly than the real room did ($\cosA$ $-0.02$ against
$+0.22$), because the filter deleted the fundamental and first formant. The
pass-through blend fixed this.

\textbf{C5. A scaling bug in that blend.} Our first implementation added a
\emph{unit-amplitude} impulse to an un-normalised measured response. The
impulse dominated and, contributing only out-of-band, produced a
band-\emph{stop} filter that removed the mid band where identity lives. The
symptom was $RT_{60}=0.00$~s. Normalising before blending resolved it.

\textbf{C6. An SNR confound in a method comparison.} Masking raises SNR at
fixed $\eps$, so comparing masked and unmasked methods at equal $\eps$
compares a quieter perturbation with a louder one. Re-running at matched SNR
reversed the apparent conclusion.

\textbf{C7. $\eps$ is absolute; SNR is relative.} A quiet source receives a
proportionally louder perturbation. Our first operating-point clip sat at
$15.1$~dB SNR where the population mean at the same $\eps$ was $23.9$~dB.
The clip re-recorded in the rooms and used in listening test 1 was therefore
regenerated from a level-normalised source, which places it at that mean.

\textbf{C8. An unmatched comparison of channel models.} Our first comparison
of measured and simulated training channels, on one clip, found measured
channels better in each of the three held-out rooms it tested. It differed in more than the channel model:
the number of channels ($3$ against $200$), their length, their normalisation,
the in-band treatment and the source of the simulated rooms. Section~\ref{sec:simvsmeas}
replaces it with a matched comparison on $20$ speakers with repeated runs.

\textbf{C9. A stationary starting point.} PGD without a channel starts from
$\delta=0$, where its objective, the cosine to the clean embedding, is at its
maximum of $1$ and the gradient vanishes; the attack moves only because
floating-point noise gives the gradient a sign. For one of the $20$ speakers
the computed gradient was exactly zero, so its perturbation stayed zero at
both budgets. We found this after the run, while checking the paper's numbers
against the raw results. It inflates PGD's mean SNR ($31.2$ instead of $24.7$~dB at
$\eps=0.004$), and because equal-SNR scaling follows the quietest
perturbation of each trial, it leaves that speaker unprotected in every
condition at equal SNR. We report the planned analysis with that speaker
included and give the values without it alongside; no conclusion changes. The
EOT conditions are not affected, because the channel moves the signal away
from the maximum. A random start would avoid the problem.

\textbf{C10. A colouring made by the deconvolution.} We chose $\lambda$ to
stop the low-frequency blow-up of C3 and did not check what it does inside the
band. Applied to a perfectly flat channel---a recording identical to the
reference sweep---our processing does not return a flat response: relative to
$1$~kHz, its $1/3$-octave level is $-30$~dB at $350$~Hz, $-2.8$~dB at
$2$~kHz and $-37$~dB at $5.5$~kHz. The power of the exponential sweep falls
as $1/f$, $296$ times below its peak at $5$~kHz, so the in-band $\lambda$
exceeds $|X|^2$ at high frequencies, and the rise of $\lambda$ toward the
band edges reaches well into the band (Section~\ref{sec:measure}). Every
measured response carries this colouring, and so does every held-out test
channel; the simulated responses, which need no deconvolution, do not. It
accounts for much of the shared colouring of Section~\ref{sec:colouring}, and
so for much of the advantage of measured over simulated training channels,
and it is consistent with the ablations (Section~\ref{sec:ablation}):
training over processed responses prepares the protection for the colouring
of the processed test channel. The physical test (Section~\ref{sec:airgap})
does not pass through this processing. We found the problem after the
control of Section~\ref{sec:colouring}, while checking what its filter
contained. A regularisation that follows the spectrum of the sweep, or the
inverse filter of~\cite{farina}, would avoid it; repeating the comparison with
the same recordings deconvolved that way is future work.

\textbf{Resolved discrepancy.} Earlier we measured PESQ $1.66$ at
$\eps=0.002$ for measured-channel EOT, against about $2.62$ in an earlier
simulated-channel run at comparable SNR, and could not say whether this was a
real perceptual difference. In the matched run, over the same $80$ trials,
PESQ at $\eps=0.002$ is $2.75$ for measured and $2.72$ for the earlier
simulated setting, at mean SNRs of $29.5$ and $29.9$~dB: the earlier gap was
not caused by the channel model.

\textbf{Practical measurement notes.} Smartphone recorder applications may
apply automatic gain control, which breaks the linear time-invariance the
measurement presumes; recordings must be checked for level pumping along the
sweep. Clipping must be checked for, because deconvolution cannot undo it. And
partially-synchronised cloud files decode as truncated audio and produce
silently wrong impulse responses.

\section{Limitations}
\label{sec:limits}

\textbf{Processing, devices and rooms are confounded.} Every measured response
and every held-out test channel passed through the same deconvolution, laptop
loudspeaker and smartphone microphone. A colouring shared by all of them
explains about $80\%$ of the advantage of measured over simulated training
channels (Section~\ref{sec:colouring}), and much of that colouring is made by
the deconvolution (C10). The comparison should be repeated with responses
deconvolved without this artefact, and with several devices. Until then, the
channel-model results of this paper describe protection through our processed
responses; of the tests against an encoder, only the physical test
(Section~\ref{sec:airgap}) is free of the processing.

\textbf{One simulator.} All simulated responses come from one corpus of
image-method rooms~\cite{ko2017}. A different simulator may narrow or widen
the gap.

\textbf{No adaptive attacker.} We do not test purification~\cite{deantifake},
denoising, or an encoder retrained on protected audio; any of these may remove
much of the protection.

\textbf{No end-to-end cloning system is evaluated.} We measure identity
extraction by speaker encoders, the component a cloning pipeline depends on,
but we do not show that a synthesiser fails to reproduce the voice. The
no-pretrained-model constraint makes this infeasible. Passing or failing a
verification threshold is not the same as producing a usable fake, and we make
no claim about the relationship between the two.

\textbf{Small encoders, limited data.} Our encoders have $0.5$--$1.7$M
parameters trained on $100$ hours. Methods achieving strong black-box transfer
ensemble several large pretrained encoders trained on thousands of hours. Our
limited transfer is more likely a consequence of surrogate weakness and
homogeneity than of the method.

\textbf{Weak verifiers under test conditions.} Both judges degrade to
$16$--$18\%$ EER under reverberation with channel-matched enrolment.

\textbf{Dependent trials.} The $80$ trials are $20$ speakers in $4$ rooms. We
therefore report speaker-level tests alongside the trial-level intervals; the
key comparison holds at both levels, and the exceptions are stated where they
occur.

\textbf{The physical test is a feasibility check.} It uses one talker's clip,
one loudspeaker and one microphone in four rooms, and enrols on re-recordings
of the \emph{same} utterance used at test time, which inflates both columns of
Table~\ref{tab:airgap}; the gap between them is the meaningful quantity.
Consumer hardware restricts the measurement band to $250$~Hz--$7$~kHz and
may contribute much of the non-linearity we did not model.

\textbf{Listening tests.} Test 1 is small and uncontrolled: $22$ untrained
listeners, one utterance, their own loudspeakers, no hearing screening. Test 2
is controlled for the playback device only by a headphone screen, runs on
listeners' own equipment ($12$ of $28$ passed all three headphone trials),
and $28$ listeners are too few to show equivalence within the margins.

\section{Conclusion}

We asked whether the channel model used to optimise a voice protection
matters, and built a protocol to answer it: four channels measured with
consumer devices, leave-one-channel-out evaluation, an independently trained
judge, a threshold derived under the test conditions, and comparisons at
equal budget and equal SNR over repeated runs.

Under this protocol, protection trained over measured channels cut an unseen
encoder's identification rate from $98\%$ to $28\%$ through held-out measured
channels, at $23.9$~dB SNR, with PESQ $2.07$ and ESTOI $0.86$. Against
simulated channels matched in number, reverberation time and post-processing,
measured channels protected better in every held-out room and every run. A
control then showed that about $80\%$ of that advantage came from a spectral
colouring shared by the measured training and test channels, much of it made
by our own deconvolution; with that colouring added, a larger simulated set
lowered the judge's similarity more than the measured channels did. In this
protocol, then, the advantage of measured channels is mostly a match to a
colouring of the test channel, and gives little evidence that measured
responses describe real rooms better. Repeating the comparison with responses
free of this artefact is the next experiment.

In a physical feasibility test with one clip in four rooms, the only test
against an encoder here that does not pass through our processing, the
protection kept its direction but lost part of its size. The modelled
channels differ from the physical ones both in the colouring of C10 and in
the non-linear stages of the chain, and modelling those stages helped only
slightly. For anyone evaluating voice protection, the practical lessons are to
pass a perfectly flat channel through any measurement processing before
trusting the responses it returns, to match conditions before comparing
channel models, to report identity, quality and intelligibility separately,
and, since in our one-clip test the modelled channel overstated the
protection, to check any modelled channel---simulated or measured---against
real recordings.

\section*{Ethics Statement}
No real person's voice was cloned or impersonated. All speech is drawn from a
public research corpus of consenting speakers, or recorded by the first
author. The method studied is defensive and provides no capability for
impersonation. Listening-test participants were volunteers who were told how
their answers would be used and gave consent before starting. In test 2 no
voice was recorded, and each participant's name and answers were encrypted so
that only the researchers could read them.

\section*{Reproducibility}
All models were trained from scratch and all code was written for this
project. Splits are speaker-disjoint with a fixed seed. The matched
comparison, the colouring control, the ablations, the repeated runs and the
operating point (Sections~\ref{sec:simvsmeas}--\ref{sec:runs}
and~\ref{sec:main}) fix the seed of every random choice and store every trial
in two files ($13{,}440$ and $5{,}280$ rows). Every result of these sections,
of Tables~\ref{tab:matched}, \ref{tab:colouring} and~\ref{tab:main} and of C9
that comes from these runs is computed from the two files by one script,
\texttt{paper\_numbers.py}, with the conventions of Section~\ref{sec:setup};
the same script runs the flat-channel check of C10. The earlier runs
(trade-off, physical test, full chain) did not seed the random choice of rooms
inside the optimisation, so a re-run reproduces them up to that randomness.
Measured impulse responses, recordings, numerical results and the script are
retained.

\section*{Digital Resources}
https://youtu.be/eUoqBk8BQzs


\end{document}